\documentclass{article}

\usepackage{arxiv}

\usepackage[utf8]{inputenc} 
\usepackage[T1]{fontenc}    
\usepackage{hyperref}       
\usepackage{url}            
\usepackage{booktabs}       
\usepackage{amsfonts}       
\usepackage{nicefrac}       
\usepackage{microtype}      
\usepackage{lipsum}		
\usepackage{graphicx}
\usepackage{natbib}
\usepackage{doi}
\usepackage{amsmath}
\usepackage{amssymb}

\title{feasibility study of HSR emittance transfer for higher EIC luminosity via a third-order resonance}

\author{ \href{https://orcid.org/0000-0002-5560-6419}{\includegraphics[scale=0.06]{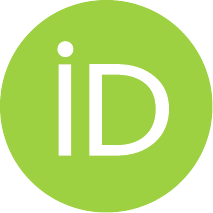}\hspace{1mm}Xiaofeng Gu}\thanks{Use footnote for providing further
		information about author (webpage, alternative
		address)---\emph{not} for acknowledging funding agencies.} \\
	Accelerator Divsion\\
	Brookhaven National Laboratory\\
	Uption, NY 11973, USA \\
	\texttt{xgu@bnl.gov} \\
	\And
	\href{https://orcid.org/0000-0001-9391-1820}{\includegraphics[scale=0.06]{orcid.pdf}\hspace{1mm}Alexei Blednykh} \\
	Electron-Ion Collider Project\\
	Brookhaven National Laboratory\\
	Uption, NY 11973, USA \\
	\And
	\href{}{\includegraphics[scale=0.06]{orcid.pdf}\hspace{1mm}Alexei Fedotov} \\
	Accelerator Divsion\\
	Brookhaven National Laboratory\\
	Uption, NY 11973, USA \\    
	\And
	\href{}{\includegraphics[scale=0.06]{orcid.pdf}\hspace{1mm}Sergei Sleckskiy} \\
	Accelerator Divsion\\
	Brookhaven National Laboratory\\
	Uption, NY 11973, USA \\  
}

\renewcommand{\undertitle}{Technical Report}

\hypersetup{
}

\setcitestyle{numbers}

\begin{document}
\maketitle





\begin{abstract}
A transverse emittance ratio of $\epsilon_x : \epsilon_y \approx 11:1$ is part of the high luminosity design of the Electron-Ion Collider (EIC), which may not be available during the early stages of operation because lack of electron cooling. Alternatively, we investigate two eittance transfer methods, which the maximum of transverse emittance ratio can reach $\epsilon_x : \epsilon_y \approx 4:1$, by redistributing transverse emittance in the 275~GeV Hadron Storage Ring (HSR) via element-by-element tracking in \texttt{Xsuite}. Both simulations start with equal horizontal and vertical normalized rms emittances of $2.50~\mu\mathrm{m\,rad}$. In the first scheme, ten skew sextupoles provide a steady drive while quadrupoles sweep the tunes through a third-order difference resonance $2q_x-q_y=0$. For a skew sextupole current of $15.0$~A and a crossing time of $176$~ms, the horizontal-to-vertical emittance ratio is $ \epsilon_x : \epsilon_y = 3.57{:}1$. In the second scheme, the betatron tunes remain fixed while the frequency of a dedicated AC skew sextupole sweeps and the emittance ratio reaches $\epsilon_x : \epsilon_y = 3.76{:}1$.
\end{abstract}


\section{Introduction}
\label{sec:motivation}
The electron-ion collider is planned to be installed at brookhaven National laboratory. To maximize its luminosity, the EIC design adopts high bunch intensities, high beam-beam parameters and flat beam sizes at the IP. According to the design of the EIC hadron storage ring (HSR), hadron beams with a large transverse emittance ratio of $\epsilon_x : \epsilon_y \approx 11:1$ ~\cite{Luo2026_EIC_LargeEmittanceRatio,eicpdr} will be generated at the injection energy using an electron cooling technique and then accelerated to high energies for collisions. Therefore, the flat beams, with an rms beam size ratio between the horizontal and vertical ones of about $11:1$, can be achieved through both unequal transverse $\beta^*$ functions at the IP, with $\beta_x^* : \beta_y^* \approx 11:1$, and this unequal transverse emittances.

The EIC will begin science operations with a staged machine configuration~\cite{weo1t02} that imposes well defined accelerator physics constraints on achievable luminosity and beam parameters. During commissioning and the first years of the EIC science program, the collider will operate in a staged configuration, in which key accelerator systems are installed and commissioned progressively. The systems, such as the Low-Energy Cooler (LEC) at injection energy in the HSR, will not be available during early operation. This will result in an equal emittances and a possible reduced luminosities with a beam size ratio $\sigma_x/\sigma_y=\sqrt{11:1}$ in HSR ring. Under this condition, to achieve higher luminosity and using a third-order resonance in HSR, emittance transfer can be implemented to produce an even flatter beam by converting the equal transverse emittances into an unequal emittance~\cite{kallestrupgu,Lee2013_Walkinshaw}. 

Transverse emittance manipulation in a circular storage ring can be classified into two categories: transverse emittance exchange and emittance transfer. For emittance exchange via linear coupling, the horizontal and vertical emittances swap when their initial emittances differ. This mechanism has been demonstrated experimentally in both electron~\cite{Kallestrup2020} and proton~\cite{Franchi2007} rings. Net emittance exchange via linear coupling cannot occur without an initial emittance imbalance~\cite{Okamoto2007_PhaseSpace}. By contrast, in emittance transfer, beam emittance is transferred from one plane to the other via a third-order resonance such as $q_x - 2q_y = \ell$~\cite{kallestrupgu}. Here $q_x$ and $q_y$ denote the fractional horizontal and vertical tunes, and $\ell$ is an integer. 

For the third-order resonance $q_x-2q_y=\ell$, commonly called the Walkinshaw resonance, has long been of interest in cyclotrons, such as Indiana University Cyclotron Facility cooler ring~\cite{Ellison1994_DifferenceResonance}. Subsequent work examined how resonances could be used deliberately to control or redistribution projected beam emittances \cite{Okamoto2007_PhaseSpace}. For the Walkinshaw resonance specifically, Lee \textit{et al.} used Hamiltonian analysis and multiparticle tracking to determine how the beam distribution changes as the tunes sweep through resonance\cite{Lee2013_Walkinshaw}. For a beam with initially equal transverse emittances, their strong emittance transfer limit gives $\epsilon_{x,f}\simeq\epsilon_0/2$ and $\epsilon_{y,f}\simeq2\epsilon_0$. This established the maximum of emittance transfer of 1:4 between two transverse plans.

For the EIC, the desired transfer goes in the opposite direction: horizontal emittance increases while vertical emittance decreases, by driving the $2q_x - q_y = \ell$ resonance with a skew sextupole~\cite{kallestrupgu}. This has been demonstrated in uncoupled one-turn-map studies using three emittance-transfer schemes~\cite{kallestrupgu}: sweeping the betatron tune through resonance with a DC skew sextupole (tune-sweep scheme), pulsing a skew sextupole near resonance at a fixed working point (pulsed scheme), and sweeping the modulation frequency of an AC skew sextupole at fixed betatron tunes (frequency-sweep scheme).

In the DC skew sextupole scheme with a quadrupole tune sweep, the skew sextupole stays on with a constant current while the resonance detuning $\delta =q_x-2q_y-\ell$ sweeps through zero. In the pulsed skew sextupole scheme, the tunes remain near resonance without changing while the skew sextupole turns on for a set duration and turns off near peak transfer. In the frequency-sweep AC skew sextupole scheme, the machine tunes stay fixed while the frequency of skew sextupole sweeps so that a sideband satisfies the resonance condition.

In terms of transfer efficiency, preliminary studies~\cite{kallestrupgu} starting from equal initial emittances show that the tune-sweep method achieves an emittance ratio of $\epsilon_x/\epsilon_y \approx 3.87$, the pulsed skew sextupole scheme reaches $\epsilon_x/\epsilon_y \approx 2.5$, and the frequency-swept scheme achieves $\epsilon_x/\epsilon_y \approx 3.9$.  This technical note extends the one-turn-map studies to element-by-element tracking in the 275~GeV EIC Hadron Storage Ring for both the tune-sweep and frequency-swept schemes with realistic lattice. We evaluate the implementation feasibility of the tune-sweep emittance transfer scheme in terms of skew sextupole availability, current limits, and tune-sweep speed, while estimating preliminary parameter requirements for the new skew sextupole needed by the frequency-swept scheme.

Besides producing a flatter beam for potential luminosity improvements, which is subject to detailed design studies, emittance transfer can also shorten the total beam cooling time. For example, it can first convert the transverse emittance ratio from $1:1$ to $4:1$, after which electron cooling reduces it further $11:1$. Alternatively, emittance transfer can be applied after cooling. In either sequence, the total cooling time required to reach both transverse emittance targets is reduced.

\begin{figure}[!ht]
\centering
\includegraphics[width=0.8\textwidth]{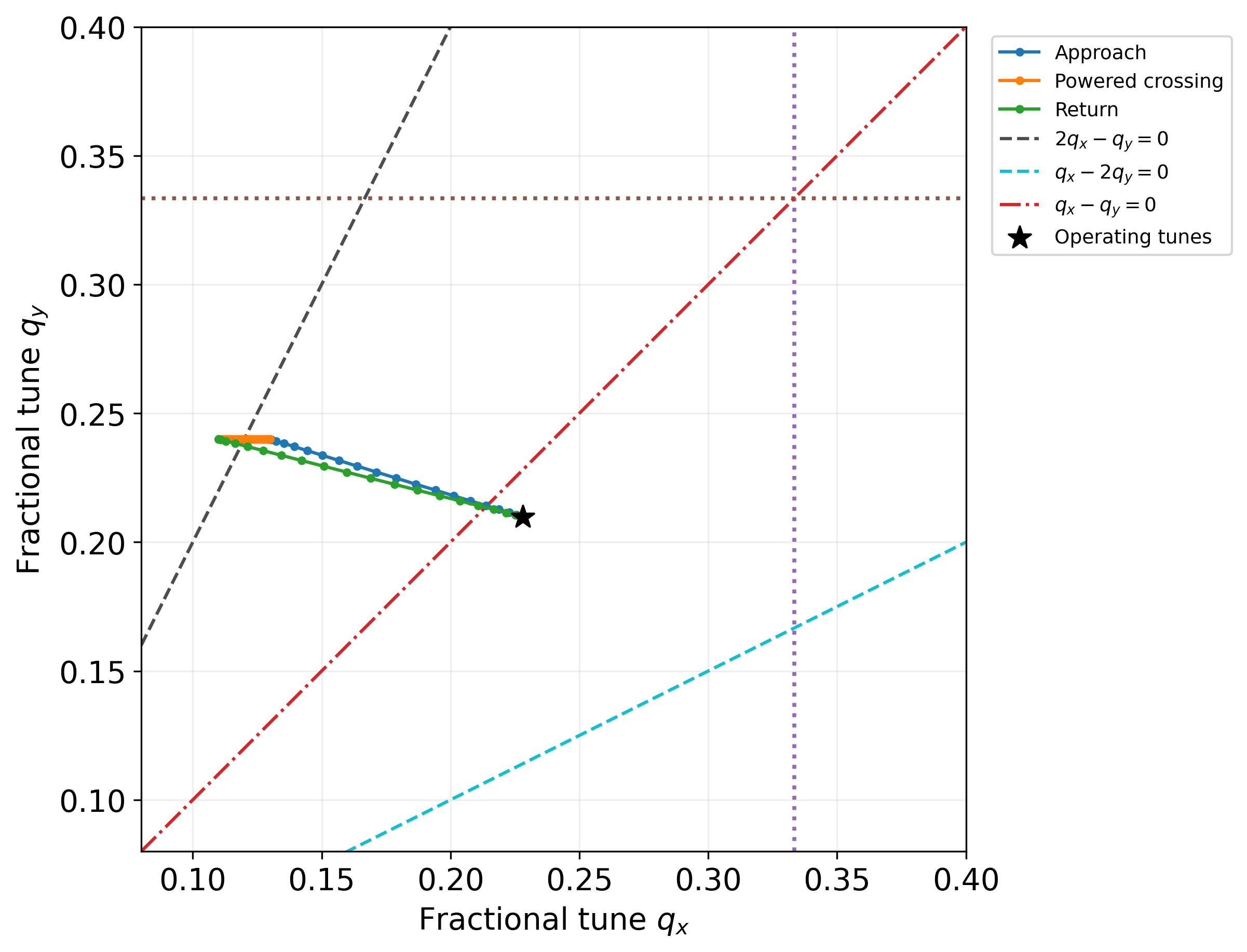}
\caption{Fractional tune trajectory $(q_x, q_y)$ through the approach, resonance crossing, and return stages relative to the nominal operating point (black star). Some third-integer resonances ($q_x = 1/3$, $q_y = 1/3$, $2q_x - q_y =0$), and the linear coupling resonance ($q_x - q_y = 0$) are also presented.}
\label{figs:Tune_Diagram}
\end{figure}

\begin{figure}[!ht]
\centering
\includegraphics[width=0.8\textwidth]{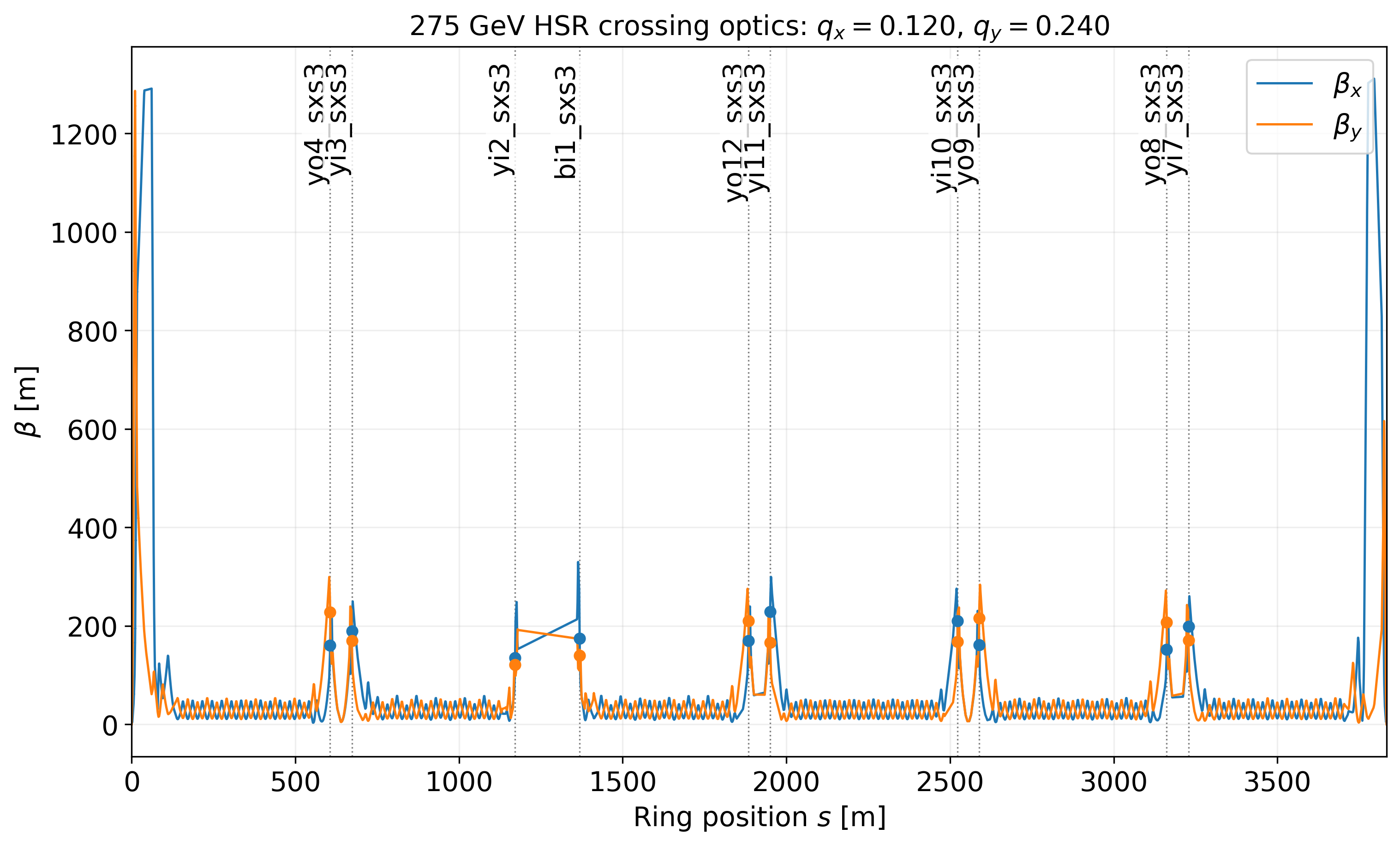}
\caption{Horizontal ($\beta_x$) and vertical ($\beta_y$) beta functions along the 275~GeV HSR lattice at the resonance-crossing midpoint optics. Markers and vertical dotted lines indicate the longitudinal positions and local beta values of the ten skew sextupoles.}
\label{figs:Beta_Fucntion_SkewSextupole}
\end{figure}

\section{Tune-sweep with DC skew sextupole}

\begin{figure}[!ht]
\centering
\includegraphics[width=0.8\textwidth]{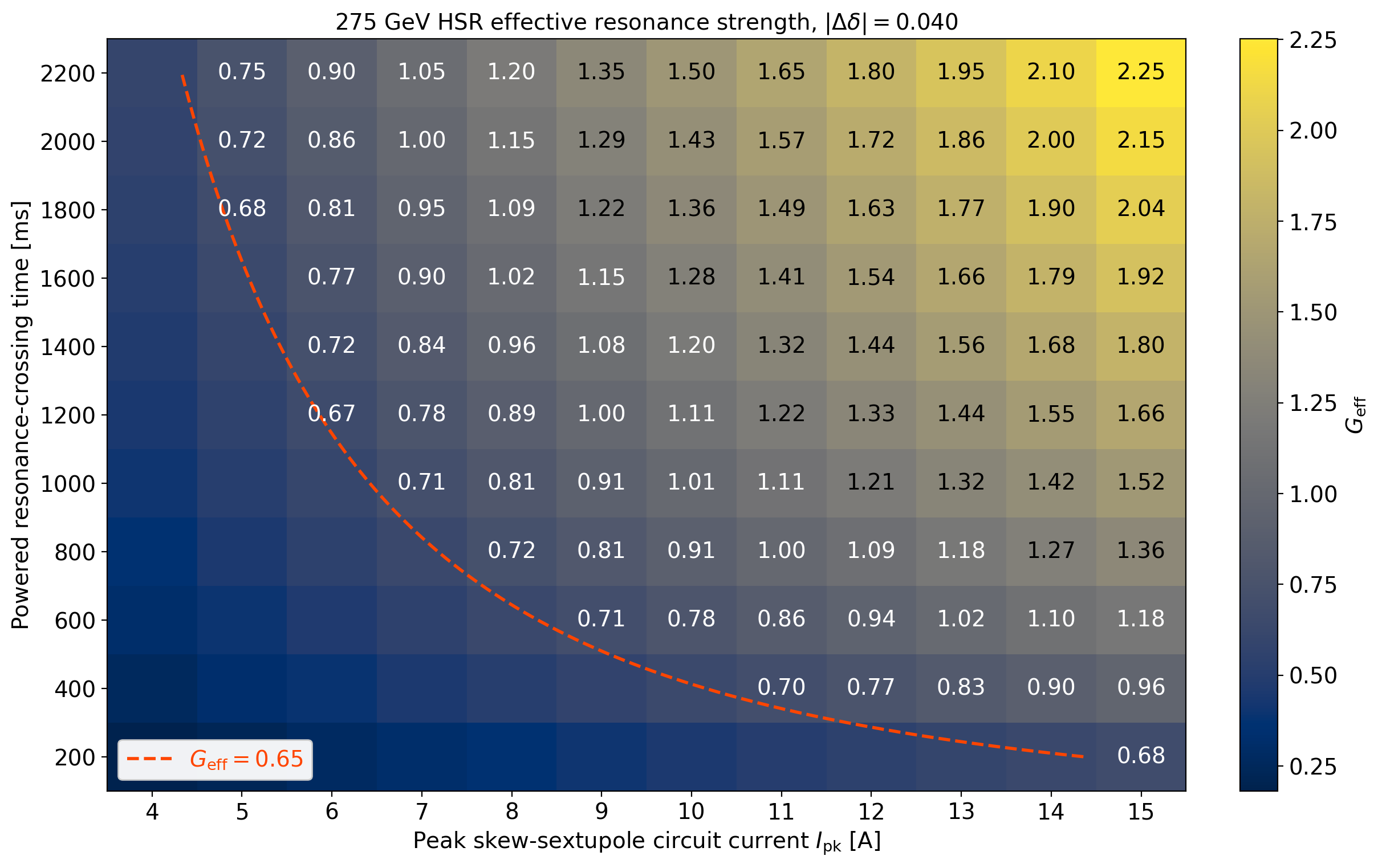}
\caption{Calculated effective strength $G_{\mathrm{eff}}$ of the $2q_x-q_y=0$ resonance in the 275~GeV HSR as a function of peak skew sextupole circuit current and crossing time. The red dashed curve marks $G_{\mathrm{eff}}=0.65$. Values above this threshold are labeled to two decimal places. We assume a normalized rms emittance of $2.5\,\mu\mathrm{m\,rad}$ ($\epsilon_{x0} \simeq 8.53\times 10^{-9}\,\mathrm{m\,rad}$) and a linear sweep of $\delta$ from $+0.020$ to $-0.020$. With an example sweep time of $T_{\mathrm{sweep}} = 1400\,\mathrm{ms}$, the crossing rate is $|\mathrm{d}\delta/\mathrm{d}n| \simeq 3.65\times 10^{-7}\,\mathrm{turn}^{-1}$. And using Eq.~\eqref{eq:skew_current_calibration} with the $15\,\mathrm{A}$ skew sextupole power supply current from Table~\ref{tab:skew_fitted_currents}, roughly one-third of the $47.5\,\mathrm{A}$ current limit, gives $|G_{2,-1,\ell}| = 6.636\,\mathrm{m}^{-1/2}$. Together, these parameters yield $G_{\mathrm{eff}} \simeq 1.797$.}
\label{figs:HSR_275GeV_Geff_from_ten_correctors}
\end{figure}

\begin{figure}[!ht]
\centering
\includegraphics[width=0.8\textwidth]{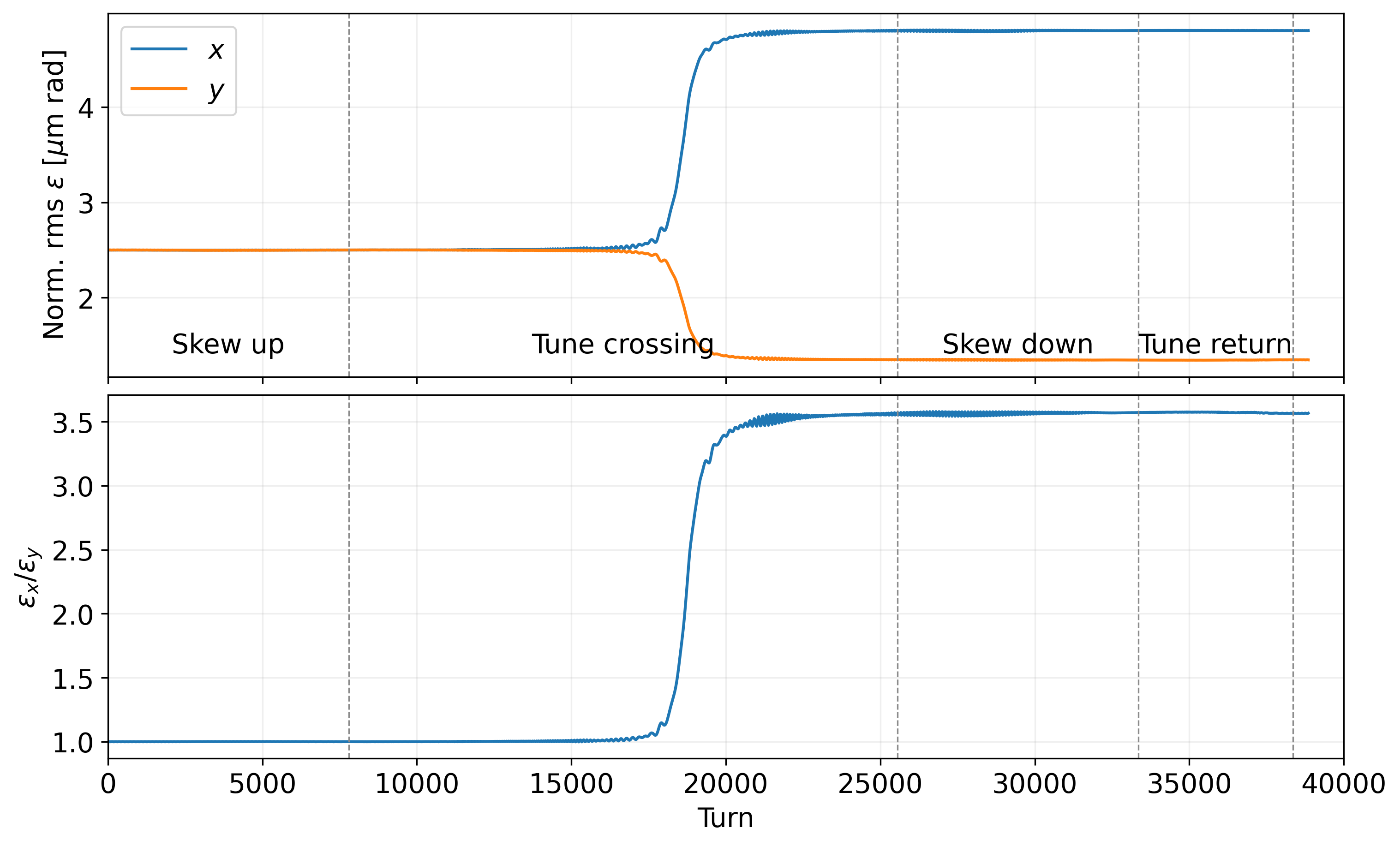}
\caption{Simulated emittance transfer in the 275~GeV HSR by
crossing the $2q_x-q_y=0$ resonance. The top panel shows the horizontal and vertical normalized rms emittances,
and the bottom plot shows their ratio $\epsilon_{nx}/\epsilon_{ny}$.
Vertical dashed lines mark the ends of the skew ramp-up,
tune crossing, skew ramp-down, and tune return.}
\label{fig:hsr275_emittance_transfer}
\end{figure}

\begin{figure}[!ht]
\centering
\includegraphics[width=0.8\textwidth]{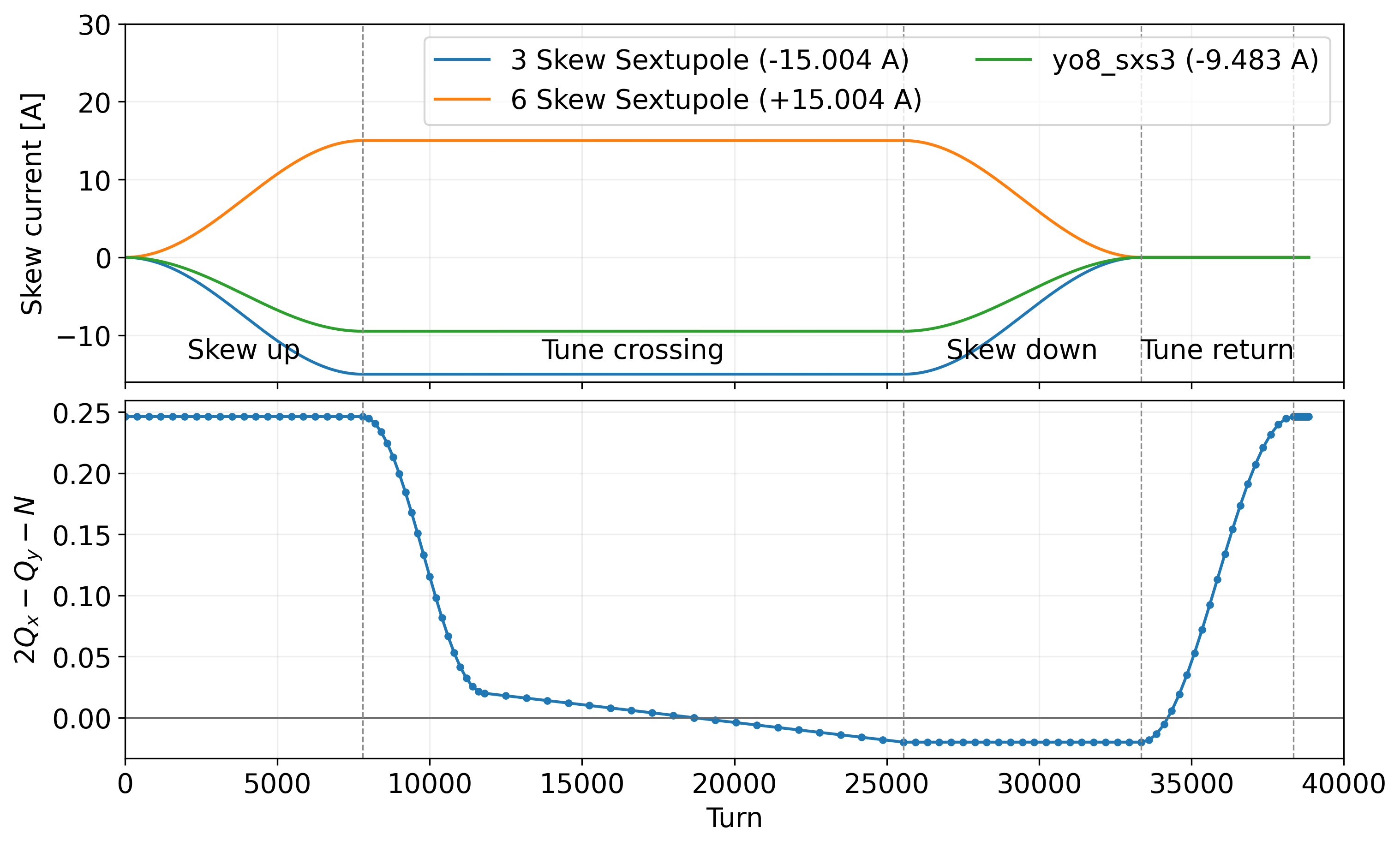}
\caption{Simulated emittance transfer in the 275~GeV HSR by
crossing the $2q_x-q_y=0$ resonance. The top panel shows
the skew sextupole current ramp, while the bottom panel shows the resonance detuning $\delta=2q_x-q_y$, Vertical dashed lines mark the ends of the skew ramp-up,
tune crossing, skew ramp-down, and tune return.}
\label{fig:skew_current_and_detuning}
\end{figure}

Using existing HSR skew sextupole magnets and power supplies, the quadrupole tune-sweep scheme is evaluated first to avoid the additional cost of a newly designed AC skew sextupole. We characterize the tune sweep by the detuning $\delta$
\begin{equation}
\delta = 2q_x - q_y - \ell,
\end{equation}
where $\ell$ is the integer resonance harmonic. Fig.~\ref{figs:Tune_Diagram} shows the fractional tune trajectory through the resonance crossing, and return to the operating tunes during HSR emittance-transfer tracking in \texttt{Xsuite}. In this model, $\delta$ varies linearly with time (the yellow line in Fig.~\ref{figs:Tune_Diagram}), giving a constant crossing rate $\dot{\delta} = \mathrm{d}\delta/\mathrm{d}t$.

\subsection{The dimensionless effective resonance strength}

\begin{table*}[htbp]
  \centering
  \caption{skew sextupole parameters at the midpoint of the 275~GeV HSR resonance crossing, $(q_x,q_y)=(0.120,0.240)$. The beta functions and phase advances are evaluated at the ten modeled skew sextupole centers. The phase $\phi_{2x-y}$ is calculated from the displayed phase advances as $360^\circ(2\mu_x-\mu_y)$ . The signed current enters separately through $K_{2s}L$ in the complex contribution $G_i$.}
  \label{tab:skew_fitted_currents}
  \begin{tabular}{lrrrrrrrrr}
    \hline\hline
    Corrector & $s$ & $\beta_x$ & $\beta_y$ & $\mu_x$ & $\mu_y$
      & $I_{275}$ & $\phi_{2x-y}$ & $K_{2s}L$ & $G_i$ \\
    & [m] & [m] & [m] & [turns] & [turns]
      & [A] & [deg] & [$\mathrm{m}^{-2}$] & [$\mathrm{m}^{-1/2}$] \\
    \hline
    \texttt{yo4\_sxs3}  &  606.250 & 160.297 & 227.807 &  4.776 &  3.722 & $-15.$ & 298.8 & $+0.0083$ & $ 0.542-0.990\mathrm{i}$ \\
    \texttt{yi3\_sxs3}  &  672.728 & 189.865 & 169.895 &  5.227 &  4.179 & $+15.$ &  99.0 & $-0.008
    $ & $ 0.187-1.139\mathrm{i}$ \\
    \texttt{yi2\_sxs3}  & 1171.379 & 135.596 & 121.345 &  8.677 &  8.221 & $+15.$ &  47.90 & $-0.0083$ & $-0.466-0.518\mathrm{i}$ \\
    \texttt{bi1\_sxs3}  & 1368.579 & 174.252 & 139.748 &  8.932 &  8.519 & $+15.$ & 124.2 & $-0.0083$ & $ 0.539-0.795\mathrm{i}$ \\
    \texttt{yo12\_sxs3} & 1884.139 & 169.354 & 210.408 & 12.985 & 12.207 & $-15.$ & 274.70 & $+0.0083$ & $ 0.096-1.142\mathrm{i}$ \\
    \texttt{yi11\_sxs3} & 1950.617 & 228.420 & 166.374 & 13.441 & 12.662 & $+15.$ &  79.2 & $-0.0083$ & $-0.257-1.350\mathrm{i}$ \\
    \texttt{yi10\_sxs3} & 2522.641 & 210.283 & 167.663 & 17.107 & 17.143 & $+15.$ &  25.60 & $-0.0083$ & $-1.147-0.545\mathrm{i}$ \\
    \texttt{yo9\_sxs3}  & 2589.119 & 161.248 & 216.049 & 17.560 & 17.598 & $+15.$ & 187.9 & $-0.0083$ & $ 1.095+0.154\mathrm{i}$ \\
    \texttt{yo8\_sxs3}  & 3162.084 & 151.668 & 207.154 & 22.355 & 21.150 & $ -9.5$ & 201.6 & $+0.0052$ & $-0.599-0.236\mathrm{i}$ \\
    \texttt{yi7\_sxs3}  & 3228.562 & 198.407 & 170.294 & 22.805 & 21.605 & $-15.$ &   1.8 & $+0.0083$ & $ 1.207+0.033\mathrm{i}$ \\
    \hline\hline
  \end{tabular}
\end{table*}

The resonance strength for a single effective skew sextupole in the one-turn model is
\begin{equation}
  G_{2,-1,\ell}
  = \frac{\sqrt{2}}{8\pi}
    \oint \beta_x\sqrt{\beta_y}\,j_3\,\mathrm{d}s,
\end{equation}
where $j_3$ is the skew sextupole strength and $s$ is the longitudinal coordinate.  

While Fig.~\ref{figs:Beta_Fucntion_SkewSextupole} shows the horizontal ($\beta_x$) and vertical ($\beta_y$) lattice beta functions along the longitudinal coordinate $s$ in the 275~GeV EIC Hadron Storage Ring at the resonance-crossing midpoint optics. Therefore, the resonance strength for the 10 skew sextupoles in HSR lattice is expressed as:
\begin{equation}
  G_{2,-1,\ell}
  = \frac{\sqrt{2}}{8\pi}
    \sum_{i=1}^{10}
    \beta_{x,i}\sqrt{\beta_{y,i}}\,(K_{2s}L)_i
    \exp\!\left[2\pi\mathrm{i}(2\mu_{x,i}-\mu_{y,i})\right].
  \label{eq:hsr_skew_drive}
\end{equation}
Here $(K_{2s}L)_i$ is the signed, integrated normalized skew sextupole strength in $\mathrm{m}^{-2}$. The beta functions and phase advances are evaluated at the skew sextupole centers in the matched optics at the resonance crossing. The phase advances $\mu_{x,i}$ and $\mu_{y,i}$ are given in turns from a common lattice origin. The normalized integrated skew sextupole strength is
\begin{equation}
  (K_{2s}L)_i = \frac{C I_i}{(B\rho)_{275}},
  \qquad
  C=-0.5067375\,\mathrm{T\,m/A},
  \label{eq:skew_current_calibration}
\end{equation}
where $(B\rho)_{275}$ is the magnetic rigidity at 275 GeV.

To characterize the adiabaticity of the resonance crossing, we combine the net driving amplitude $|G_{2,-1,\ell}|$ with the initial horizontal geometric rms emittance $\epsilon_{x0}$ and the per-turn detuning sweep rate $|\mathrm{d}\delta/\mathrm{d}n|$ into the dimensionless effective resonance strength $G_{\mathrm{eff}}$ and it is expressed as below:
\begin{equation}
  \begin{aligned}
    G_{\mathrm{eff}}
    &= |G_{2,-1,\ell}|
      \sqrt{\frac{\pi\epsilon_{x0}}
      {|\mathrm{d}\delta/\mathrm{d}n|}}, \\
    &= |G_{2,-1,\ell}|
      \sqrt{\frac{\pi\epsilon_{x0}T_{sweep}}
      {|\delta|}}
      \label{eq:effective_resonance_strength}
  \end{aligned}
\end{equation}

Eq.~\eqref{eq:effective_resonance_strength} gives $G_{\mathrm{eff}}\propto I_{\rm pk}\sqrt{t_{\rm sweep}}$. Thus, halving the peak current of skew sextupole requires a fourfold increase in  crossing time to maintain the same effective strength. Physically, $G_{\mathrm{eff}}$ governs the degree of transverse emittance exchange during a dynamic crossing: larger values correspond to stronger, slower crossings with more complete emittance transfer.

Figure~\ref{figs:HSR_275GeV_Geff_from_ten_correctors} shows how a longer crossing time reduces the current required to reach a given effective resonance strength, with $G_{\mathrm{eff}} \gtrsim 0.65$ highlighted. While the extent of the transfer is quantified by
\begin{equation}
  \mathrm{FEG}
  = \left|\frac{\Delta\epsilon_x}{\epsilon_{x0}}\right|
  + \left|\frac{\Delta\epsilon_y}{\epsilon_{y0}}\right|.
\end{equation}
For an initially round beam, with one-turn simulations in Ref.~\cite{kallestrupgu}, the ideal transfer $(\epsilon_0,\epsilon_0)\rightarrow (2\epsilon_0,\epsilon_0/2)$ gives $\mathrm{FEG}=1.5$ or a final emittance ratio of $4{:}1$, with $G_{\mathrm{eff}}\gtrsim0.6$. 

\subsection{The Emittance Transfer tracking with Xsuite}


With the parameters in Table ~\ref{tab:skew_fitted_currents} and the fractional tune trajectory ($q_x$, $q_y$) in Fig.~\ref{figs:Tune_Diagram},  the emittance transfer is acheived via the element-by-element HSR tracking. First, the skew sextupole currents are ramped up and held fixed while the quadrupoles move the tunes to $(0.130,0.240)$ (the right end of the yellow line in Fig.~\ref{figs:Tune_Diagram}). Then, the lattice tune is moved to the matched end working point $(q_x,q_y)=(0.110,0.240)$ (the left end of the yellow line in Fig.~\ref{figs:Tune_Diagram}). As the beam crosses the resonance with 13\,750 turns (~176 ms), the horizontal emittance grows and the vertical emittance decreases. Finanlly, the tune is moved to its initial working point and then the skew currents ramp to zero. 

In Fig.~\ref{fig:hsr275_emittance_transfer}, the top plot shows the horizontal and vertical normalized rms emittances during emittance transfer. The lower plot shows the corresponding rise in \(\varepsilon_x/\varepsilon_y\) from an initial value near 1 to 3.57 at the end of simulation. The top plot of Fig.~\ref{fig:skew_current_and_detuning} shows the programmed currents in the ten skew sextupole while the lower panel shows the signed detuning \(\delta=2q_x-q_y\), which passes from positive to negative through the third-order difference resonance at \(\delta=0\). 

The ratio remains close to its post-crossing value as the skew currents ramp down and the tunes return to their initial working point, showing that the beam retains its horizontal-to-vertical emittance asymmetry over the tracked interval. 

\section{Frequency-sweep with AC skew sextupole}

\begin{figure}[!ht]
\centering
\includegraphics[width=0.8\textwidth]{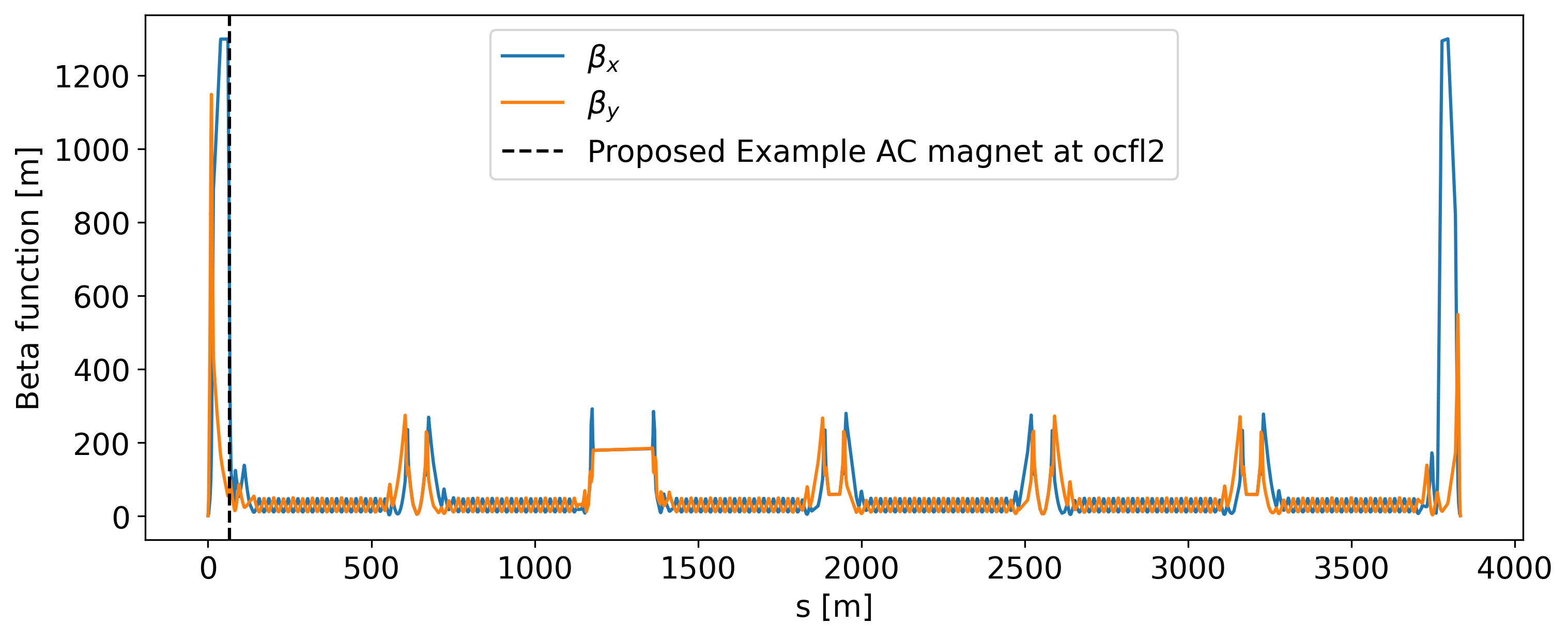}
\caption{Fractional tune trajectory ($q_x$, $q_y$) across simulation stages relative to resonance lines and the operating tune point.}
\label{figs:Beta_Fucntion_ACSextupole}
\end{figure}

\begin{figure}[!ht]
\centering
\includegraphics[width=0.8\textwidth]{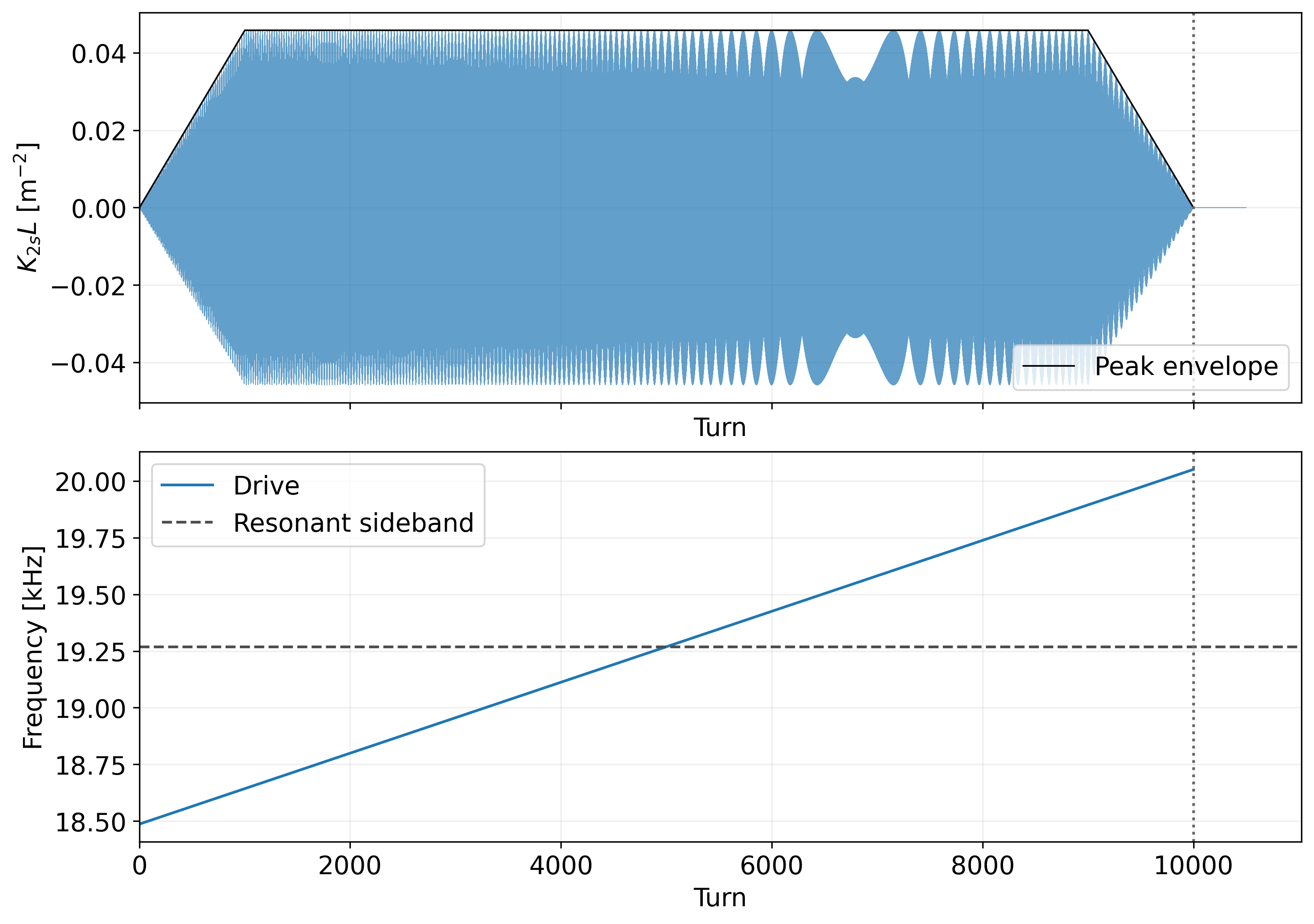}
\caption{Skew sextupole excitation strength ($K_{2s}L$) and AC drive frequency evolution versus turn across the chirp and hold stages. The amplitude envelope $A(n)$ in Eq.~\ref{eq:ac_skew_strength} rises linearly during the first $1000$~turns, remains at unity as the drive crosses resonance near turn $5000$, and falls linearly to zero during the final $1000$~turns.}
\label{figs:ac_drive_strength_and_frequency}
\end{figure}

\begin{figure}[!ht]
\centering
\includegraphics[width=0.8\textwidth]{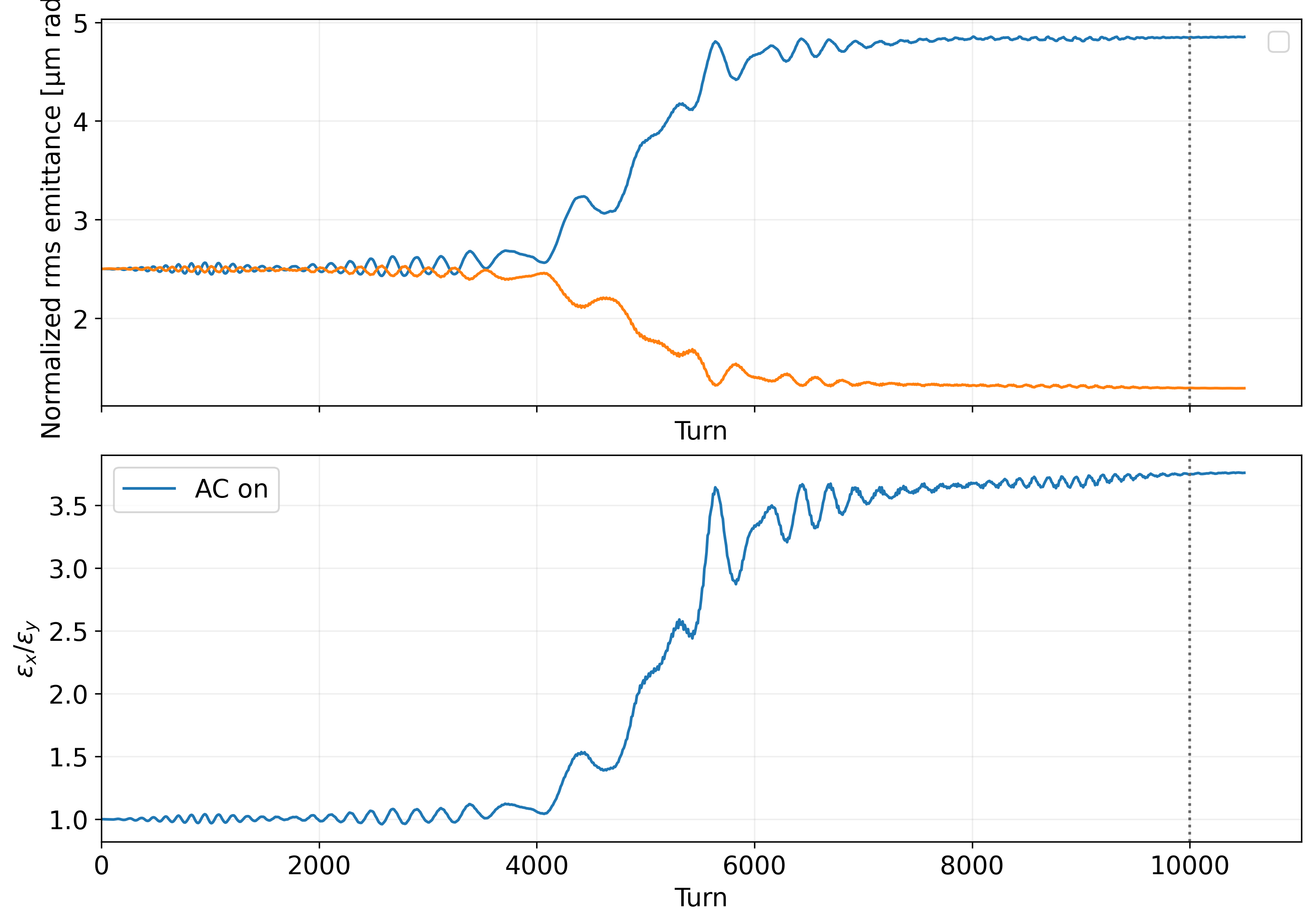}
\caption{ Horizontal and vertical normalized RMS emittances and emittance ratio ($\epsilon_x / \epsilon_y$) for the AC-on case across turns..}
\label{figs:ac_on_emittance_and_ratio}
\end{figure}

In this section, the frequency sweep scheme of transverse emittance transfer is studied. For a sinusoidal excitation, the skew sextupole strength can be written in time $t$ as
\begin{equation}
  j_3(t)=j_{3,\max}\sin(2\pi f_{\rm ac}t),
  \label{eq:ac_skew_field}
\end{equation}
where $j_{3,\max}$ is the peak normalized skew sextupole strength and $f_{\rm ac}$ is the excitation frequency in Hz. 

As it is shown in Fig.~\ref{figs:Beta_Fucntion_ACSextupole}, we model one dedicated AC skew sextupole as a thin kick at $s=66.199$~m, at the center of the drift interval beginning at \texttt{ocfl2}. The center optics are $\beta_x=517.083$~m and $\beta_y=82.301$~m, giving $\beta_x\sqrt{\beta_y}=4690.963~\mathrm{m}^{3/2}$. Of the $2.180$~m modeled drift length, we assume $1.680$~m of effective magnetic length, allowing $0.250$~m at each end. Installation clearance at this candidate location remains to be verified. 

For the HSR working point considered here, the driven sideband satisfies
\begin{equation}
\begin{aligned}
  2q_x-q_y\pm\nu_{\rm ac}&=0,
  \qquad\\
  \nu_{\rm ac}&=\frac{f_{\rm ac}}{f_{\rm rev}}
  \end{aligned}
  \label{eq:ac_skew_sideband}
\end{equation}
where $\nu_{\rm ac}$ is the corresponding drive tune in cycles per turn. Thus, sweeping the AC skew sextupole frequency through $\nu_{\rm ac}$ brings one sideband through resonance. As the frequency passes through this condition, successive skew sextupole kicks can add coherently and transfer vertical betatron action into the horizontal plane. The quadrupole settings remain fixed throughout the sweep. 

For turn index $n=0,\ldots,N-1$, the drive tune is
\begin{equation}
  \begin{aligned}
    \nu_{\mathrm{ac}}(n) &= \nu_i + \alpha n, \\
    \alpha &= \frac{\nu_f - \nu_i}{N - 1}
  \end{aligned}
  \label{eq:ac_sweep_rate}
\end{equation}

We track 275~GeV protons element by element in \texttt{Xsuite}~\cite{Iadarola2024_Xsuite} using a HSR lattice. The loaded fractional tunes are $(q_x,q_y)=(0.228130,0.209845)$, and the quadrupole settings remain fixed throughout tracking. These tunes give a resonant drive tune of $2q_x-q_y=0.24642$, corresponding to $f_{\mathrm{ac}}=19.269$~kHz. We sweep the skew sextupole linearly from $\nu_f=0.236$ to $\nu_i=0.256$ cycles per turn, or from $18.487$ to $20.051$~kHz, over $N=10{,}000$ turns ($127.883$~ms). 

By turn \(n\), the number of completed oscillations is the average frequency over those turns multiplied by \(n\). For a linear sweep, this gives
\begin{equation}
\frac{\Phi(n)}{2\pi}
=\frac{\nu_i+\nu_{\rm ac}(n)}{2}\,n
=\nu_i n+\tfrac12\alpha n^2.
  \label{eq:ac_skew_phase}
\end{equation}

The integrated skew sextupole strength is
\begin{equation}
  (K_{2s}L)(n) = (K_{2s}L)_{\mathrm{pk}}\,A(n)\sin\!\left[2\pi\left(\nu_i n + \tfrac{1}{2}\alpha n^2\right)\right],
  \label{eq:ac_skew_strength}
\end{equation}
The dimensionless envelope $A(n)$ controls the amplitude of the AC skew sextupole field during frequency sweep. 

The top plot in Fig.~\ref{figs:ac_drive_strength_and_frequency} shows the integrated skew sextupole strength $K_{2s}L$ ($\mathrm{m}^{-2}$) alongside the peak envelope curve ($\text{peak} \times \text{envelope}$), and the bottom panel shows the AC Drive frequency (in $\mathrm{kHz}$) relative to the dashed resonant sideband reference line $f_{\mathrm{ac}}=19.269$~kHz. 

In the top plot of Fig.~\ref{figs:ac_drive_strength_and_frequency}, the dip of strength near turn 5,600 is because the nominal frequency sweep from $\nu_f=0.236$ to $\nu_i=0.256$ cycles/turn passes through \(0.250\) cycles/turn there. At that frequency, successive passages are \(90^\circ\) apart. For example, if the first passage is at \(45^\circ\), the four sampled kicks are \(+0.707,+0.707,-0.707,-0.707\) times the peak. As the frequency sweeps through \(0.250\), those four sampling phases slowly shift relative to the crests, producing the blue outline. So the magnet’s peak field stays constant across the plateau, while the kick experienced by the beam varies with its arrival phase.

We estimate the required peak strength from the resonant Fourier component of the sinusoidal drive. Each sideband has half the peak amplitude, giving the first-order estimate
\begin{equation}
  G_{\mathrm{eff}}^{\mathrm{AC}} = \frac{\sqrt{2}}{16\pi}\,\beta_x\sqrt{\beta_y}\,|K_{2s}L|_{\mathrm{pk}}\sqrt{\frac{\pi\epsilon_{x0}}{|\alpha|}},
  \label{eq:ac_geff_estimate}
\end{equation}
where $\epsilon_{x0}$ is the initial horizontal \emph{geometric} rms emittance. Using half the sinusoidal peak amplitude for the resonant sideband, the first-order design target $G_{\rm eff}^{\rm AC}=0.700$ gives $|K_{2s}L|_{\rm pk}=0.045823~\mathrm{m}^{-2}$. At 275~GeV, this corresponds to a peak integrated gradient of $42.033~\mathrm{T/m}$, or $25.017~\mathrm{T/m^2}$ over the assumed effective length.

If the RHIC skew sextupole transfer fucntion calibration $|C_{\mathrm{RHIC}}| = 0.5067375~\mathrm{T/(m\,A)}$ applies to an effective magnetic length of $0.750~\mathrm{m}$ and the proposed magnet provides the same skew sextupole transfer function, its integrated transfer coefficient scales with effective length. For the proposed $1.680~\mathrm{m}$ magnet, this gives the new designed skew sextupole transfer function $|C_{\mathrm{AC}}| = |C_{\mathrm{RHIC}}|(1.680/0.750) = 1.135~\mathrm{T/(m\,A)}$. The required above integrated gradient of $42.033~\mathrm{T/m}$ then corresponds a peak current of $37.0~\mathrm{A}$, approximately $78\%$ of the assumed $47.5~\mathrm{A}$ limit.

In Fig.~\ref{figs:ac_on_emittance_and_ratio}, the top panel plots normalized rms emittances for the horizontal and vertical planes during this frequency sweep emittance transfer scheme, and the bottom panel plots the emittance ratio $\varepsilon_x / \varepsilon_y$. At the end of the  sweep and emittance transfer, the transverse emittance ratio can reach approximately $\varepsilon_x : \varepsilon_y =3.75{:}1$.

\section{Challenges of Implementing Emittance Transfer Schemes on the EIC}\label{sec:Challenges}

In this technical note, the feasibility of two emittance transfer schemes are evaluated via single-particle element-by-element tracking in \texttt{Xsuite}~\cite{Iadarola2024_Xsuite} using the HSR lattice without particle loss, which neglects machine effects present in a realistic HSR. 

Evaluating the net benefit of emittance transfer requires more realistic tracking which accounts for the space-charge tune spread if it happens at injection energy, the different responses of core and large-amplitude particles to resonance islands, and collective effects as the bunch distribution evolves. The study should also quantify particle losses and, for polarized beams, assess how the tune ramp and resonance crossing affect polarization. For example, beam loss during third-order resonance crossing can be investigated experimentally in a storage ring such as the Brookhaven Alternating Gradient Synchrotron (AGS). In 2014, Dutheil \textit{et al.}~\cite{Dutheil2014_AGS_LowEnergy, Meot2016_AGS_Zgoubi} found simulated particle losses near the $2Q_y-Q_x$ resonance when tracking through nonlinear field maps of the helical snake magnets, whereas all $528$ simulated particles survived when the snakes were represented by first-order matrices. 

Furthermore, for the tune-sweep scheme with DC skew sextupoles, Fig.~\ref{figs:Tune_Diagram} shows that returning the beam to its original working point after emittance transfer crosses the linear coupling resonance $q_x - q_y = \ell$, which would induce renewed transverse emittance coupling between the horizontal and vertical planes. To avoid this unwanted recoupling, a new working point should be selected.

For the frequency-sweep scheme using a dedicated AC skew sextupole, the installation location of the newly designed magnet and its required strength must be further investigated and verified. Because a stronger skew sextupole drive can also excite unwanted nonlinear resonances, we should scan both the drive strength and the sweep rate to identify operating parameters that achieve the target emittance transfer with acceptable beam loss.

For further HSR studies, the tune-sweep sequence can be revisited by moving the tunes from the operating point to $(0.130, 0.240)$ with the skew sextupoles switched off, ramping the ten skew sextupole correctors up to their fitted currents and holding them fixed before and during the resonance crossing, and finally ramping down the skew sextupoles and returning the beam to the operating tunes.

\section{Conclusion}

Element-by-element tracking in the 275~GeV HSR shows that the $2q_x-q_y$ difference resonance can redistribute initially equal transverse proton emittances. With ten DC skew sextupole correctors, the beam retained an emittance ratio of $3.57{:}1$. A single frequency-sweep AC skew sextupole produced a ratio of $3.76{:}1$. In each case, the reduction in vertical emittance persisted after the added drive was removed.

The two schemes impose different hardware and optics requirements. The DC scheme uses a peak corrector current of $15.0$~A and requires a tune path with adequate control of linear coupling. For this scheme, the exsiting skew sextupole has engouth strength which can be even lower with longer tuen sweep time. 

While the AC scheme avoids a quadrupole tune ramp, it requires a dedicated magnet. According to preliminary studies, a skew sextupole peak current of $37.0~\mathrm{A}$—approximately $78\%$ of the assumed $47.5~\mathrm{A}$ limit—is needed. This estimate requires further confirmation of the reference corrector's beta function and effective length, as well as the field per ampere delivered at the beam over the $18.49$--$20.05~\mathrm{kHz}$ sweep

Assessing the benefit for collisions requires further studies. Assessing any reduction in cooling time also requires following both transverse emittances to their target values. Future work could extend the HSR study to emittance transfer between the transverse and longitudinal degrees of freedom. Kim and Sessler discussed emittance exchange using a transverse RF deflecting cavity and dispersive beam optics~\cite{KimSessler2006}. In a compact storage ring, Kaneta \textit{et al.} studied nonlinear coupling resonances for electron-beam conditioning~\cite{Kaneta2009}. More directly applicable to the HSR, Bojt\'ar proposed using an RF quadrupole to bring a circulating beam temporarily onto a synchrobetatron resonance~\cite{Bojtar2008}. An HSR study could test whether this mechanism reduces a transverse emittance while keeping the bunch length and momentum spread within the ring acceptance.

\section*{Acknowledgments}
This work is supported by the U.S. Department of Energy (DOE) Office of Nuclear Physics under Award Number DE-SC0023518. This work is also supported by Brookhaven Science Associates, LLC under Contract No. DE-SC0012704, and by the DOE Office of Science.

The authors would also like to acknowledge D. Xu, K. Hock for their helpful suggestions.

\bibliographystyle{unsrtnat}
\bibliography{apssamp.bib}

\end{document}